\documentclass[a4paper,UKenglish,cleveref]{lipics-v2021}

\usepackage{mathtools}

\title{Termination is Undecidable for Linear Constraint Loops over the Integers}
\titlerunning{Termination of Linear Constraint Loops over the Integers}

\author{Toghrul Karimov}{MPI-SWS, Saarland Informatics Campus, Saarbr\"ucken, Germany}{}{https://orcid.org/0000-0002-9405-2332}{}
\author{Jo\"el Ouaknine}{MPI-SWS, Saarland Informatics Campus, Saarbr\"ucken, Germany}{}{https://orcid.org/0000-0003-0031-9356}{}
\author{James Worrell}{University of Oxford, Oxford, UK}{}{https://orcid.org/0000-0001-8151-2443}{}
\authorrunning{T. Karimov, J. Ouaknine, and J. Worrell}
\Copyright{Toghrul Karimov, Jo\"el Ouaknine, and James Worrell}
\hideLIPIcs

\newcommand{\Z}{\mathbb{Z}}
\newcommand{\N}{\mathbb{N}}
\newcommand{\seq}[1]{(#1)_{n \in \N}}
\newcommand{\up}{\mathsf{U}}
\newcommand{\down}{\mathsf{D}}
\newcommand{\opening}{\mathsf{O}}
\newcommand{\release}{\mathsf{R}}
\newcommand{\wait}{\mathsf{wait}}
\newcommand{\incoming}{\operatorname{In}}
\newcommand{\outgoing}{\operatorname{Out}}

\begin{document}
\nolinenumbers
\maketitle

\begin{abstract}
  A linear constraint loop over $d$ integer-valued variables is given by a system $A x + B x' \ge c$, where $A, B \in \Z^{k \times d}$, $c \in \Z^k$, and $x, x'$ respectively denote the values of the variables before and after a transition.
  We prove that it is undecidable whether every run of a given loop from every initial state is finite.
  This holds even for fixed $d$ and $k$ and for loops in which only finitely many states are reachable from each initial state.
\end{abstract}

\section{Introduction}\label{sec:introduction}

A \emph{linear constraint loop} is a non-deterministic loop given by a single system of linear inequalities $A x + B x' \ge c$.
The interpretation is that the loop can transition from $x$ to $x'$ in one iteration if and only if this system is satisfied.
The \emph{termination problem} is to decide, given $A, B, c$, whether every run from every initial state is finite.
In this paper we study termination over $\Z$.
Thus a loop is non-terminating if and only if there exists an infinite sequence $\seq{x_n}$ in $\Z^d$ such that $A x_n + B x_{n + 1} \ge c$ for all $n$.
We take the entries of $A, B, c$ to be integers, which we can always achieve for rational input by clearing denominators.

For deterministic loops with affine updates and linear guards, termination over the reals with strict guards was shown decidable by Tiwari~\cite{Tiwari2004}.
Braverman~\cite{Braverman2006} extended this result to arbitrary linear inequalities and to loops over the rationals.
Over the integers, decidability for affine updates with integer coefficients was shown by Hosseini et al.~\cite{HosseiniOuaknineWorrell2019}.

For non-deterministic loops, Guilmant et al.~\cite{GuilmantEtAl2024} showed decidability of termination over the reals in dimension two.
In~\cite{KarimovOuaknineWorrell2026} we proved decidability over the reals in arbitrary dimension.
Wang and Tan~\cite{WangTan2026} subsequently showed that non-termination over the rationals, as well as over the reals, is in $\mathsf{NP}$.
Over the integers, Ben-Amram et al.~\cite{BenAmramGenaimMasud2012} obtained an $\mathsf{EXPSPACE}$ lower bound by simulating a Petri net with a prescribed initial marking.
Wang and Tan~\cite[Section~8.2]{WangTan2026} showed that the same lower bound holds when the initial state is unrestricted.
We refer the reader to~\cite{BenAmramEtAl2026} for a survey of termination problems for linear-constraint programs.

Our main result is the following.
\begin{theorem}\label{thm:main}
  Termination is undecidable for linear constraint loops over the integers.
\end{theorem}

In fact, the loops that we construct have the following property.
One of the variables, say $L$, does not change during a run, and all other variables take values between $-L$ and $L$.
Thus, given an initial state, we can decide termination from this state simply by exploring a finite graph.
What is undecidable is whether \emph{there exists} a choice of $L$ for which the corresponding graph contains a cycle.
We can moreover fix both the number of variables and the number of inequalities (see \Cref{cor:fixed}).

\subsection{Overview of the proof}\label{sec:overview}

We reduce Hilbert's tenth problem to non-termination.
Suppose we are given a polynomial equation in several unknowns and would like to check whether it has a solution in non-negative integers.
How can we even multiply two numbers using linear constraints?

It suffices to be able to square a number, since $2 a b = (a + b)^2 - a^2 - b^2$.
Starting with two variables $u, v$ equal to zero, perform $n$ iterations of the update
\[
  u' = u + 1, \qquad v' = v + u
\]
followed by $n$ iterations of the same update with $+1$ replaced by $-1$.
For example, for $n = 3$ the successive values added to $v$ are $0, 1, 2, 3, 2, 1$.
In general we obtain $u = 0$ and $v = n^2$.
Note that we need not remember $n$.
We can guess how long to stay in each of the two phases, and test at the end whether $u = 0$.

It is now fairly straightforward to construct a finite automaton whose transitions update a vector $y$ of integer variables, such that some accepted word takes $y$ from zero to zero if and only if the given equation has a solution.
Moreover, all updates have the same linear part.
This last point is important since we have at our disposal a \emph{single} system of linear inequalities.

How do we turn this finite computation into an infinite run?
We would like to repeat the computation, each time checking that $y$ is zero at the end.
It does not suffice to check that $y$ is zero after some number of repetitions.
For example, consider the equation $X^2 = 2$.
Trying successively $X = 2, 1, 1$ gives errors $2, -1, -1$, whose sum is zero, although the equation has no solution.

The main difficulty is to implement the following seemingly innocuous instruction.
On a designated transition, check that $y = 0$, and on all other transitions leave $y$ unrestricted by this test.
We can easily introduce a variable $b$ taking values in $\{0, 1\}$ that tells us whether we are executing the designated transition.
However, the condition $b y = 0$ is non-linear, and we do not know a priori how large $y$ can be.

Instead we construct a \emph{clock} with a non-negative integer variable $C$ and impose
\[
  -C' \le y_i \le C'
\]
for each coordinate $y_i$ on every transition.
At the designated transition the clock forces $C' = 0$.
During the computation we can arrange for $C'$ to be as large as we wish.
The clock itself consists of three variables growing at different rates.
At each step we choose a non-negative integer and subtract it from all three variables.
The proof that the clock works boils down to the identity
\[
  x^6 - 2 x^7 + x^8 = x^6 (x - 1)^2 .
\]
A single clock, initialised in a fixed manner, only gives us a fixed amount of time.
Using two clocks alternately, we can arrange for one to check the initialisation of the other, giving us arbitrarily long intervals in which to perform the computation.

What if we start in the middle of a computation?
We adapt a construction of Wang and Tan~\cite[Section~8.2]{WangTan2026} to ensure that every infinite run contains a complete computation starting and ending with all the relevant variables equal to zero.

\section{Encoding a Diophantine equation}\label{sec:word}

Write $\N = \{0, 1, \ldots\}$.
We use the undecidability of Hilbert's tenth problem over $\N$~\cite{Matiyasevich1971}.
By moving terms with negative coefficients to the other side of the equation and introducing a variable for each intermediate sum and product, we can assume that we are given a system of linear equations and equations of the form $X Y = Z$.
Replacing the latter by $W = X + Y$ and $W^2 - X^2 - Y^2 = 2 Z$, with $W$ a fresh variable, we obtain a system $\mathcal{S}$ of equations of the form
\begin{equation}\label{eq:diophantine}
  \gamma + \sum_{i = 1}^{\ell} (\alpha_i X_i + \beta_i X_i^2) = 0 ,
\end{equation}
where all coefficients are integers.

\begin{lemma}\label{lem:word}
  Given $\mathcal{S}$, we can construct a regular language $\mathcal{L}$ of non-empty words and an update $y' = M y + d_e$ for each letter $e$, with $M$ and the $d_e$ integral, such that $\mathcal{S}$ has a solution over $\N$ if and only if some word in $\mathcal{L}$ takes $y$ from zero to zero.
\end{lemma}
\begin{proof}
  Let $\mathcal{L}$ be given by the regular expression
  \[
    \#\, \up_1^* \down_1^* \cdots \up_\ell^* \down_\ell^* .
  \]
  Introduce a variable $u_i$ for each unknown $X_i$ and a variable $v$ for each equation~\eqref{eq:diophantine}.
  The vector $y$ consists of all these variables.
  The letter $\up_i$ increments $u_i$ by one and $\down_i$ decrements $u_i$ by one.
  All other letters leave $u_i$ unchanged.
  On every letter the variable $v$ corresponding to~\eqref{eq:diophantine} is updated according to
  \[
    v' = v + \sum_{i = 1}^{\ell} \beta_i u_i + \delta ,
  \]
  where $\delta = \gamma$ on $\#$, $\delta = \alpha_i$ on $\up_i$, and $\delta = 0$ on all remaining letters.
  In particular, only the translation part of the update depends on the letter.

  Suppose we start with $y = 0$.
  For all $u_i$ to be zero at the end of the word it is necessary and sufficient that the two blocks corresponding to $X_i$ have the same length $n_i$ for each $i$.
  In this case $u_i$ is zero outside its two blocks, and the sum of its values just before the successive updates in these blocks is
  \[
    \sum_{j = 0}^{n_i - 1} j + \sum_{j = 1}^{n_i} j = n_i^2 .
  \]
  Hence the final value of each $v$ is precisely the left-hand side of the corresponding equation evaluated at $(n_1, \ldots, n_\ell)$.
  The result follows.
\end{proof}

\section{A clock}\label{sec:clock}

We first consider finite computations.
We refer to the transition from the state at time $t$ to the state at time $t + 1$ as \emph{step} $t$.
Our clock consists of three non-negative integer variables $C_6, C_7, C_8$, which we think of as the balances of three accounts.
At each step we multiply the three balances by $2^6, 2^7, 2^8$, respectively, possibly deposit one unit in one of the accounts, and make a payment of the \emph{same} amount from each account.
More precisely, for $j \in \{6, 7, 8\}$ we have
\begin{equation}\label{eq:clock}
  C_{j,t + 1} = 2^j C_{j,t} + \delta_{j,t} - R_t ,
\end{equation}
where $\delta_{j,t} \in \{0, 1\}$ indicates a deposit in account $j$ and $R_t$ is a non-negative integer.

An \emph{opening} of the clock consists of three deposits, one in each of the accounts $C_6, C_7, C_8$, in this order, at steps $a < b < c$.
We designate a step after $c$ as the \emph{release} of the clock, at which we require $R_t \ge 1$.
The clock can be opened any number of times, with each new opening starting strictly after the preceding release.
These are the only deposits.
Note that we allow payments at \emph{all} steps.
In particular, all we need in order to specify a release in~\eqref{eq:clock} is to change the lower bound on $R_t$ from $0$ to $1$.

Call an opening \emph{balanced} if $b - a = 4h$ and $c - b = 3h$ for some positive integer $h$.
Why choose the gaps in this manner?
Suppose that the clock starts at zero, and that we make no payments up to (but excluding) step $r = a + 28h$.
At step $r$, the amounts available for payment from the three deposits coincide, since
\begin{equation}\label{eq:common-value}
  6(r - a) = 7(r - b) = 8(r - c) = 168h .
\end{equation}
Thus we can release the clock at step $r$ by paying $2^{168h}$, after which all three balances are zero.
We next show that, assuming that the clock eventually returns to zero, this is the only possibility.
Importantly, we do not assume that any subsequent opening is balanced.

\begin{lemma}\label{lem:clock}
  Consider a finite computation in which the three balances are zero at both ends.
  Suppose that the clock is opened and released at least once, and that the first opening is balanced with gaps $4h, 3h$.
  Then the first release and the first positive payment both occur at step $r = a + 28h$.
  Moreover, $R_r = 2^{168h}$ and all three balances are zero immediately afterwards.
\end{lemma}
\begin{proof}
  Let $t_0$ be the first step at which we make a positive payment.
  Such a step exists and occurs no later than the first release.
  In particular, all deposits belonging to subsequent openings occur strictly after $t_0$.

  Let $x_t = 2^{r - t}$ and $H = 2^{168h}$.
  For each $j \in \{6, 7, 8\}$ multiply~\eqref{eq:clock} by $x_t^j$ and sum over all steps of the computation.
  Since $2^j x_t^j = x_{t - 1}^j$ and the initial and final balances are zero, we obtain
  \begin{equation}\label{eq:payment}
    \sum_t R_t x_t^j = \sum_t \delta_{j,t} x_t^j = H + E_j .
  \end{equation}
  Here $H$ is the contribution of the first opening by~\eqref{eq:common-value}, and $E_j$ is the contribution of all subsequent openings.

  First suppose for simplicity that the clock is opened only once.
  Then $E_6 = E_7 = E_8 = 0$.
  Adding the equations for $j = 6, 8$ and subtracting twice the equation for $j = 7$ gives
  \[
    \sum_t R_t x_t^6 (x_t - 1)^2 = 0 .
  \]
  Every summand is non-negative, and $x_t = 1$ only for $t = r$.
  Hence the entire payment has to be made at step $r$.

  What if the clock is opened again?
  Write $W_t = \max(x_t^6, x_t^8)$.
  All deposits contributing to $E_j$ occur after $t_0$, and at most one unit is deposited in account $j$ at each step.
  Hence
  \[
    0 \le E_j \le x_{t_0}^j \sum_{n \ge 1} 2^{-jn}
    = \frac{x_{t_0}^j}{2^j - 1} \le \frac{W_{t_0}}{63} .
  \]
  Taking the same linear combination of~\eqref{eq:payment} as above, we now obtain
  \[
    \sum_t R_t x_t^6 (x_t - 1)^2 = E_6 - 2 E_7 + E_8 \le \frac{2}{63} W_{t_0} .
  \]
  For $t \ne r$, either $x_t \le 1/2$ or $x_t \ge 2$, and hence $x_t^6 (x_t - 1)^2 \ge W_t / 4$.
  It follows that
  \begin{equation}\label{eq:off-time}
    \sum_{t \ne r} R_t W_t \le \frac{8}{63} W_{t_0} < W_{t_0} .
  \end{equation}
  Now $R_{t_0}$ is a positive \emph{integer}.
  If $t_0 \ne r$, the summand corresponding to $t_0$ alone is at least $W_{t_0}$, a contradiction.
  Thus $t_0 = r$ and $W_{t_0} = 1$.

  Since no subsequent opening has begun by step $r$, the amount available in each account at this step is $H$.
  By~\eqref{eq:payment} for $j = 6$ and~\eqref{eq:off-time},
  \[
    0 \le H - R_r = \sum_{t \ne r} R_t x_t^6 - E_6 \le \sum_{t \ne r} R_t W_t < 1 .
  \]
  Again by integrality, $R_r = H$.
  Thus all three balances are zero immediately after step $r$.
  If the release were later, we would have to make a positive payment at the release without having received any further deposits, which is impossible.
\end{proof}

\section{Checking a computation}\label{sec:checking}

We now return to the language $\mathcal{L}$ and the updates of \Cref{lem:word}.
Consider a finite directed graph with a distinguished vertex $o$ and a self-loop at $o$ called the \emph{wait} edge.
Traversing an edge takes one step.
We equip the graph with the variables $y$ of \Cref{lem:word}, two copies $P, Q$ of the clock of \Cref{sec:clock}, and one further integer variable $z$.
We describe the graph by specifying the paths that start at $o$, leave $o$ and return to $o$ for the first time.
Call such a path a \emph{pass}.

\subsection{The order of the transitions}

Write $\opening_i$ for the $i$th opening, starting with $i = 0$, and $\release_i$ for its release.
The even-numbered openings use $P$ and the odd-numbered ones use $Q$.
At the beginning of a pass we open $P$ with gaps $4, 3$.
We then repeat the following operation an arbitrary positive number of times.
Open the other clock, and release the previously opened clock.
In the last repetition, immediately before the release, read a word $w \in \mathcal{L}$, one letter per step.
Finally release the remaining clock and return to $o$.

For example, a pass with three openings has the form
\[
  \opening_0(P) \qquad
  \opening_1(Q) \quad \release_0(P) \qquad
  \opening_2(P) \quad w \quad \release_1(Q) \qquad
  \release_2(P) .
\]
Here $\release_0$ will check that $\opening_1$ is balanced, and $\release_1$ will check both that $\opening_2$ is balanced and that $w$ takes $y$ from zero to zero.

We allow arbitrarily many intervening steps, possibly none, between consecutive deposits and between consecutive events in the above description, subject to the fixed gaps of $\opening_0$.
An intervening step has no deposit, release or letter.
There are no intervening steps within $w$ or between its last letter and the ensuing release.
An empty block of $w$ consumes no step.
All these requirements are regular.
In particular, the graph need only remember which clock is to be released next, the phase of the current opening, and, when reading $w$, a state of a finite automaton for $\mathcal{L}$.
The two fixed gaps in $\opening_0$ can be implemented by paths of fixed length.
The first deposit leaves $o$ and the final release returns to $o$, with no intermediate visit to $o$.

\subsection{The updates and guards}

Both clocks follow~\eqref{eq:clock} at every step, with independent payments and with deposits and releases as specified above.
When reading a letter $e$ of $w$ we apply the update $y' = M y + d_e$.
At every other step we apply $y' = M y$.
Thus, for example, the variables $v$ of \Cref{lem:word} continue to add the respective sums $\sum_i \beta_i u_i$ even when we are not reading a word.

Consider an opening other than the first one of a pass, with deposits at steps $a < b < c$.
We increment $z$ by $3$ at every step in $[a,b)$ and decrement it by $4$ at every step in $[b,c)$, including the intervening steps.
At all other steps we leave $z$ unchanged.
The total change in $z$ during this opening is
\begin{equation}\label{eq:gap}
  3(b - a) - 4(c - b) ,
\end{equation}
which is zero if and only if the opening is balanced.

Finally, for each coordinate $q$ of $(z,y)$ we impose the following inequalities at \emph{every} step.
\begin{equation}\label{eq:test}
  - (C_6^P)' \le q \le (C_6^P)' , \qquad
  - (C_6^Q)' \le q \le (C_6^Q)' .
\end{equation}
Here $C_j^P, C_j^Q$ denote the respective balances of the two clocks.
Note that we bound the \emph{current} value of $q$ by the \emph{successor} balances.
In particular, if a release empties either clock, then $z$ and $y$ must both be zero just before that release.
A wait at $o$ has no deposits, no release and no letter, and leaves $z$ unchanged.
All the above updates and inequalities apply to waits as well.

\subsection{Correctness of the construction}

By a computation in the graph we mean a path together with values of all the variables satisfying the updates and guards at each step.
We say that a clock is at zero if all three of its balances are zero.

\begin{proposition}\label{prop:pass}
  Suppose that a computation from $o$ back to $o$ contains at least one pass and starts and ends with all variables equal to zero.
  Then the word read in its first pass takes $y$ from zero to zero.
  Conversely, given any such word in $\mathcal{L}$, we can construct a single pass reading this word and starting and ending with all variables equal to zero.
\end{proposition}
\begin{proof}
  Consider the first pass of the given computation.
  Any preceding waits preserve zero.
  Write $\opening_0, \ldots, \opening_N$ for the openings in this pass, where $N \ge 1$.
  We show by induction on $i$ that $\opening_i$ is balanced and that $\release_i$ empties its clock.

  The gaps of $\opening_0$ are fixed to be $4, 3$.
  Hence \Cref{lem:clock} applied to $P$ shows that $\release_0$ empties $P$.
  Note that we apply the lemma to the \emph{whole computation}, as we do not know that $P$ is at zero at the end of the first pass.

  Suppose now that $\release_i$ empties its clock and $i < N$.
  It follows from~\eqref{eq:test} that $z = 0$ at $\release_i$.
  Since the preceding release (or the beginning of the pass for $i = 0$), the only changes to $z$ are those corresponding to $\opening_{i + 1}$.
  Indeed, all three deposits of $\opening_{i + 1}$ occur in this interval.
  At the beginning of the interval $z$ was zero, by the induction hypothesis and~\eqref{eq:test} if $i > 0$, and by initialisation otherwise.
  Thus~\eqref{eq:gap} vanishes for $\opening_{i + 1}$, as required.

  The clock of $\opening_{i + 1}$ is at zero just before this opening.
  Indeed, either it has not been used yet or it was emptied at $\release_{i - 1}$, and a clock at zero stays at zero until the next deposit.
  Applying \Cref{lem:clock} to this clock from the beginning of $\opening_{i + 1}$ to the end of the whole computation shows that $\release_{i + 1}$ empties it.
  This completes the induction.

  In particular, $\release_{N - 1}$ empties its clock.
  Its source is precisely the state reached after reading the last letter of $w$, so $y = 0$ there by~\eqref{eq:test}.
  Before reading the first letter we also had $y = 0$, since all preceding updates of $y$ were homogeneous.
  This proves the first assertion.

  Conversely, let $w \in \mathcal{L}$ take $y$ from zero to zero.
  We need to arrange for a sufficiently long interval to read $w$ and for both bounds in~\eqref{eq:test} to be sufficiently large throughout this interval.
  We give an explicit choice of the steps of the deposits and releases.
  For convenience number the first step of the pass $10$.
  For $0 \le i \le N$, where $N$ will be chosen sufficiently large, let
  \begin{equation}\label{eq:times}
    h_i = 2^i, \qquad (a_i, b_i, c_i, r_i) = h_i (10, 14, 17, 38) .
  \end{equation}
  Make the three deposits of $\opening_i$ at $a_i, b_i, c_i$ and release the clock at $r_i$.
  Each opening is balanced and $r_i = a_i + 28 h_i$.
  At each release pay $2^{168 h_i}$ from the corresponding clock and make no other payments.
  By~\eqref{eq:common-value} this empties the clock.

  To see why the openings and releases occur in the required order, fix $0 \le i < N$ and write $h = h_i$.
  Assuming for example that $i$ is even, the steps in~\eqref{eq:times} are interleaved as follows, omitting the entries whose indices exceed $N$.
  \[
    \begin{array}{c|cccccccc}
      \text{step} & 10h & 14h & 17h & 20h & 28h & 34h & 38h & 40h \\ \hline
      P & a_i & b_i & c_i & & & & r_i & a_{i + 2} \\
      Q & & & & a_{i + 1} & b_{i + 1} & c_{i + 1} & &
    \end{array}
  \]
  In particular, the clock of $\opening_i$ is released after the last deposit of $\opening_{i + 1}$ and before its own next opening, if any.
  During $\opening_{i + 1}$, at step $t = a_{i + 1} + s$ with $0 \le s \le 14h$, we have $|z| \le 4s$.
  The successor balances in~\eqref{eq:test} are $64^{t - a_i}$ and $64^{t - a_{i + 1}}$ in some order, so both are at least $64^s \ge 4s$.
  At the end of this opening $z$ is again zero.

  Finally take $i = N - 1$.
  We have $4h - 1$ steps strictly between $c_N = 34h$ and $r_{N - 1} = 38h$.
  Choose $N$ large enough that $w$ fits in this interval and read it ending at step $r_{N - 1} - 1$.
  Both successor balances in~\eqref{eq:test} are at least $64^{14h}$ throughout the word, since $a_N = 20h$.
  Increasing $N$ if necessary, we can assume that this bound exceeds the absolute value of every coordinate of $y$ encountered when reading the fixed word $w$ from zero.
  Elsewhere $y$ is zero.
  After the last two releases all variables are zero, as required.
\end{proof}

\section{From finite computations to infinite runs}\label{sec:loop}

It remains to encode the graph of \Cref{sec:checking} by a single linear constraint loop and to dispense with the prescribed initial and final values of the variables.
For both purposes we adapt the construction of Wang and Tan~\cite[Section~8.2]{WangTan2026}.

Let $E$ be the edge set of the graph.
Introduce one integer variable $\xi_e$ for each $e \in E$.
We require
\[
  \xi, \xi' \ge 0, \qquad \sum_{e \in E} \xi_e = \sum_{e \in E} \xi'_e = 1 .
\]
Thus precisely one coordinate of $\xi$ is $1$ and the others are $0$.
The selected edge is the one to be traversed at the current step.
Writing $\incoming(p)$ and $\outgoing(p)$ for the sets of edges entering and leaving a vertex $p$, respectively, we impose for every $p$ the equality
\[
  \sum_{e \in \incoming(p)} \xi_e = \sum_{e \in \outgoing(p)} \xi'_e .
\]
This ensures that the target of the current edge is the source of the next one.

Every deposit and release indicator, the increment of $z$, and the translation in the update of $y$ are linear functions of $\xi$.
For example, if $d_e$ denotes the translation on edge $e$ (zero when no letter is read), the update of $y$ is
\[
  y' = M y + \sum_{e \in E} \xi_e d_e .
\]
For each clock we can eliminate the payment variable altogether.
Suppressing the superscript identifying the clock, let
\[
  R = 64 C_6 + \delta_6 - C'_6 .
\]
Require $R$ to be at least the release indicator of this clock, and substitute this expression for $R$ in the updates of $C_7$ and $C_8$ in~\eqref{eq:clock}.
We require all balances to be non-negative at both endpoints and include~\eqref{eq:test} on every transition.
Note that all of these constraints are linear in the current and successor variables.

We now add two integer variables $L, Z$.
Write $S$ for the sum of the six current balances and $\xi_{\wait}$ for the coordinate of the wait edge at $o$.
We require
\begin{equation}\label{eq:budget}
  L' = L, \qquad 0 \le Z, Z' \le L, \qquad Z' = Z + 2 S + 1 - 2 \xi_{\wait} .
\end{equation}
For each remaining variable $q$, including the edge selectors, we also require $-L \le q, q' \le L$.
The value of $L$ is chosen as part of the initial state.
Writing each equality as two inequalities, we have obtained a single system $A x + B x' \ge c$ with integer coefficients.

\begin{proof}[Proof of \Cref{thm:main}]
  Suppose the constructed loop has an infinite run.
  At every step $Z$ either increases by at least one or decreases by one.
  The latter happens precisely on a wait at $o$ with both clocks at zero.
  On such a step, since we make no deposits, non-negativity of the balances forces both payments to be zero.
  Hence the successor balances are zero as well.
  By~\eqref{eq:test}, $z$ and $y$ are zero at the source of the wait, and their updates preserve zero.

  Since $Z$ is bounded, it must decrease infinitely often.
  Moreover, the run cannot consist entirely of waits from some point onwards.
  Indeed, after the first decrease in such a suffix the clocks would stay at zero and $Z$ would decrease at every subsequent step.
  We can therefore choose two decreases with a non-wait step between them.
  The part of the run strictly between these two steps describes a computation from $o$ back to $o$ containing at least one pass, with both clocks, $z$ and $y$ zero at both ends.
  By \Cref{prop:pass} its first word takes $y$ from zero to zero.
  Hence $\mathcal{S}$ has a solution by \Cref{lem:word}.

  Conversely, given a solution of $\mathcal{S}$, \Cref{lem:word,prop:pass} yield a single pass starting and ending with both clocks, $z$ and $y$ zero.
  Let $H$ be the sum of the increments of $Z$ along this pass.
  All these increments are positive since the pass contains no wait.
  Choose $L$ at least $H$ and large enough to bound the absolute values of all the variables of the graph throughout the pass.
  Start with $Z = 0$, execute the pass, and append $H$ waits at $o$.
  Each wait decreases $Z$ by one, restoring $Z$ to zero after the last wait.
  Repeating this sequence of edges, with the first edge of the pass selected again at the end of the last wait, gives a periodic integer run.

  Thus the constructed loop is non-terminating if and only if $\mathcal{S}$ has a solution over $\N$.
  This proves the theorem.
\end{proof}

Note that the above proof also shows that it is undecidable whether a given linear constraint loop admits a periodic integer run.
Indeed, whenever the loop constructed in the reduction admits an infinite run, it admits a periodic one.

\begin{corollary}\label{cor:fixed}
  There exist fixed $d$ and $k$ for which termination of linear constraint loops over the integers with $d$ variables and $k$ inequalities is undecidable, even if only finitely many states are reachable from each initial state.
\end{corollary}
\begin{proof}
  Fix a recursively enumerable set $T \subseteq \N$ that is not recursive.
  By the Davis--Putnam--Robinson--Matiyasevich theorem~\cite{Matiyasevich1971}, there exists a polynomial $F$ with integer coefficients such that $n \in T$ if and only if $F(n, X_1, \ldots, X_s) = 0$ has a solution over $\N$.
  Apply the reduction of \Cref{sec:word} once to the fixed equation $F(X_0, X_1, \ldots, X_s) = 0$.
  Given $n$, add the single equation $X_0 - n = 0$ to the resulting system.
  Only the translation on the letter $\#$ for this last equation depends on $n$.
  In particular, the graph and the numbers of variables and inequalities are independent of $n$.
  Finally, from any given initial state the value of $L$ is fixed and bounds all coordinates in absolute value on every transition.
\end{proof}

\paragraph*{Methodology and AI use.}
The proofs and the writing have been developed together with ChatGPT 6.3 Astra.

\bibliographystyle{plainurl}
\bibliography{references}

\end{document}